\documentclass[11pt,a4paper]{article}

\usepackage[T1]{fontenc}
\usepackage[utf8]{inputenc} 
\usepackage{graphicx}
\usepackage{amsmath,amssymb}
\usepackage{cite}
\usepackage[colorlinks=true,linkcolor=blue,citecolor=blue,urlcolor=blue]{hyperref}
\usepackage{QCDEX2026}

\newcommand{\bea}{\begin{eqnarray}}
\newcommand{\eea}{\end{eqnarray}}
\newcommand{\be}{\begin{equation}}
\newcommand{\ee}{\end{equation}}

\begin{document}

\noindent\includegraphics[width=0.4\textwidth]{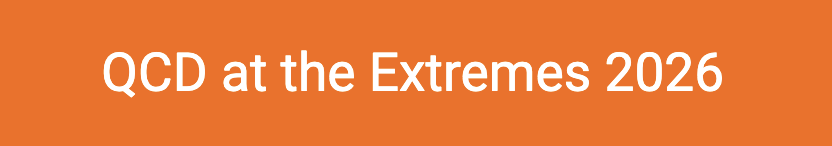}\par
\vspace{0.6em}
\begin{center}
  {\LARGE\bfseries Viscosity, entanglement and parton distributions\par}
  \vspace{0.8em}
  {\large
    O.V.~Teryaev$^{1,2,3,4}$    
    \par}
  \vspace{0.5em}
  {\small
  $^{1}$Joint Institute for Nuclear Research, 141980 Dubna, Moscow region, Russia\par
$^2$Moscow State University, 119991, Moscow, Russia\par
  $^3$Dubna State University,
  141980 Dubna, Moscow Region, Russia \par
$^4$Moscow Center for Advanced Studies,
Kulakova str. 20, Moscow 123592, Russia \par}
\vspace{0.35em}
  {\small $^{*}$Corresponding author: \href{mailto:teryaev@theor.jinr.ru}{teryaev@theor.jinr.ru}\par}
  \vspace{0.35em}
  {\small\itshape refereed by the conveners of QCDEX2026\par}
\end{center}
\vspace{0.5em}



\begin{abstract}

The structure of the matrix elements of Energy Momentum Tensor (EMT) emerging in the moments of Generalized Parton Distributions and Generalized Distribution Amplitudes are considered.
The constraints due to equivalence principle (as EMT provides the coupling to gravity) are discussed.
 The extensions of Equivalence Principle (ExEP) providing its validity for quarks and gluons separately are considered. The appearance of the structure related to viscosity and the role of entanglement of hadrons is pointed out. The comparison with viscosity related to the entanglement generated by horizons is performed.
  The extreme acceleration and vorticity in the strongly interacting medium may be considered as a superstrong "equivalent" gravity with Planck mass substituted by that of proton. The possible phase transition for the temperatures close to Unruh temperature and its relation to hadronization are discussed. It is mentioned that comparison of Hawking and Unruh temperatures implies that the inertial observer of Unruh effect corresponds to the black hole interior in the Hawking one.
 The role of ExEP in this phase transition may be in the hiding of hadrons from equivalent gravity action after the hadronization.

\end{abstract}


\vspace{1.0cm}

\section{Gravitational Formfactors and Equivalence Principle}

The matrix elements of Energy-Momentum Tensor (EMT) for Dirac fermion appeared first \cite{Kobzarev:1962wt} in the context of  its coupling to gravity.   This consideration resulted in the proof of the zero value of Anomalous Gravitomagnetic Moment (AGM) as a consequence of Equivalence Principle (EP). 

Its another natural manifestation appeared to be \cite{kobzarev1966spin} the equal precession frequencies of (quantum) spin and (classical) orbital angular momenta. 
Note that for the case of the rotating frame (like Earth) the latter property may look like a trivial one for observers from distant stars. 
At the same time, it became nontrivial \cite{Teryaev:2020syj, Vergeles:2022mqu} if the meausrement of quantum spin is performed by the device in the rotating frame. Here quantum measurement in the non-inertial frame appears to be quite practical, which is also manifested in the case of Unruh effect \cite{Unruh:1976db} that will be discussed in more detail below. 

The nullification of all the dipole moments of particles with any (integer) spin was deduced \cite{kobsarev1970consequences} from the conservation laws of momentum and angular momentum, so that EP was justified as a low-energy theorem.  The conservation laws were applied \cite{Ji:1996ek} for the (symmetric Belinfante) EMT formfactors of hadrons  allowing one to determine the partition of momentum and tota; angular momentum between quarks and gluons. The extraction of EMT formfactors from the data using the Ji's Sum Rules was the first boost for the development of the concept of Generalized Parton Distributions (GPDs) \cite{Ji:1996nm,Radyushkin:1997ki}.

The application of results of \cite{Ji:1996ek} for the gravitational 
interactions of hadrons \cite{Teryaev:1999su,Teryaev:2016edw} provided a unique way to study the gravity couplings of quarks and gluons separately. Moreover, it was conjectured that EP is also (approximately) valid for them separately, constituting the Extended Equivalence Principle (ExEP, the abbreviation which may be also understood as Exact Equipartition, pointing to the equal fractions 
of momentum and angular momentum carried by quark and gluons 
as it follows from \cite{Ji:1996ek}). This property is definitely violated in pQCD  \cite{Brodsky:2000ii} but may be restored in NPQCD \cite{Teryaev:1999su,Teryaev:2016edw} due to confinement and chiral symmetry breaking. 

\section{Gravitational Formfactors, Viscosity and Entaglement}

If one considers the analog of EMT of fluid (rather than that of elastic body like in  \cite{Polyakov:2018zvc}) 
one may introduce the viscosity-like formfactors 
\cite{Teryaev:2022pke} .  

It is possible to consider them in time-like region where 
time-like gravitational formfactors may be extracted from the data
\cite{Kumano:2017lhr} by using formalism of Generalized Distribution amplitudes (GDAs) \cite{Diehl:1998dk} related to GPDs by crossing 
and Radon transform \cite{Teryaev:2001qm, Gabdrakhmanov:2019bqm}. 
The viscosity formfactor of meson pair with invariant mass squared $s$, total momentum $P$ and relative momentum $\Delta$ is:
\begin{eqnarray}
\langle \pi \eta (P, \Delta) |T_i^{\alpha \nu}|0 \rangle_{\mu^2}= E_i (s, \mu^2) P^{\alpha} \Delta^{\nu}.
\end{eqnarray}
One may observe here the entanglement of produced mesons. As they are spinless, its 
most popular formulation exploring spin \cite{Bohm:1957zz} is not directly applicable. The situation is more close to the case considered in the classical original papers \cite{Einstein:1935rr,Bohr:1935af}. As in our case the two-particle state is described 
by total and relative (four-dimensional) momenta, rather than by the relative coordinate and total momenta, as in \cite{Einstein:1935rr,Bohr:1935af}, one may consider here the uncertainty and complementarity between energy and time \cite{Aharonov:1961mka}. Note that consideration of GPDs rather than GDAs channel in \cite{Teryaev:2022pke} may lead to the entanglement in time and action on the past, like it was recently considered \cite{Teryaev:2025hmw} for the case of two-photon processes described by axial anomaly.  

The relation between entanglement and viscosity is also manifested by the "entanglement viscosity" \cite{Chirco:2010xx, Lapygin:2025zhn, Khakimov:2026sct, Prokhorov:2026swu, Prokhorov:2026ebn} emerged due to the horizons responsible for Hawking and Unruh  effects. 

It is important that this approach saturates the famous KSS bound \cite{Kovtun:2004de}
for viscosity being the natural explanation of its smallness. Note that its counterparts 
for formfactors may be the smallness of anomalous GDA $E$ \cite{Teryaev:2022pke}
corresponding in the perturbative limit \cite{Song:2025zwl} to the small deviation of 
$\eta$ distribution amplitude from the pion one. 
  
\section{Entanglement Viscosity and Phase Transition at Unruh Temperature: Falling into the Black Hole?}

The entanglement viscosity may be naturally attributed to Unruh radiation, 
and its specific properties became quite important. The unique role is played by the strongly interacting matter produced in heavy-ion collisions where extremely large 
ac(de)celeration may lead \cite{Prokhorov:2025vak} to the Unruh temperature comparable to the thermodynamic  one and even exceeding it, contrary to the  general theorem  \cite{Bisognano:1976za,Becattini:2017ljh}. 

This situation is pointing out to some  instability and phase transition \cite{Prokhorov:2019hif, Prokhorov:2023dfg} which may be associated with hadronization, thermalization and falling into black hole. Here I am going to present some new arguments in favor of that including also the possible connection with ExEP.

Let us first discuss the similarity between Hawking and Unruh effects. It immediately follows from observation that Eq. (6.5) in the lectures \cite{Witten:2024upt} corresponds to Rindler metric with horizon $\rho=4GM$. The factor 2 difference with the expression for  Schwarzschild horizon $R=2 GM$ may be understood as the equality of acceleration of Rindler frame to that at the Schwarzschild horizon (resulting, in turn, in the equality of Hawking and Unruh temperatures expressed in terms of these accelerations):
\begin{eqnarray}
a_U=\frac{1}{\rho}= \frac{1}{4GM}=\frac{GM}{(2GM)^2}=\frac{GM}{R^2}=a_H.
\end{eqnarray}   
Continuing the comparison between Hawking and Unruh effects, one may follow the fate of the particle pairs produced by gravitational field or acceleration. The one detected by the observer outside black hole for Hawking effect should correspond to the one exciting the accelerated detector for Unruh effect. As a counterpart, the particle falling into black hole should correspond to the one detected by {\it inertial} observer! 

Note that this can be seen already at the classical level. While the observer starting to move at the position $x_0$ from the inertial one with constant (in her/his frame) acceleration $a$ exceeding $c^2/x_0$ will never see the light signal sent by inertial observer, the latter
will have the full information about the accelerating colleague in due time.

This analogy is supported by the fact that it is inertial observer (operating the detector like STAR, ALICE, BM@N or MPD) who detects the thermalized hadrons. This is also in line with the conjecture \cite{Prokhorov:2023dfg} of transition to the thermalized hadrons phase,  which, in turn,  was based on the theory of fast thermalization due to Unruh effect \cite{Kharzeev:2005iz, Castorina:2007eb}.

The additional support may come from ExEP, which is approximately valid \cite{Polyakov:2018exb} also for $\bar c$ terms, providing the deviation from equivalence principle for acceleration.  If  acceleration leads to the hadronization, ExEP prevents the reverse process, when the disbalance between action to quarks and gluons may dissolve them.

Let us finally mention, that the small viscosity which we may now attribute to acceleration and entanglement  is also observed by the inertial observer.

\section{Conclusions}

The equivalence principle and it extension appears to be related to gravitational formfactors, viscosity phenomena and entanglement. The qualitative picture is compatible
with the phase transition to thermal hadrons at Unruh temperature, with the inertial 
observer effectively being inside the black hole.

{\sl Acknowledgements.} I am indebted to V.I. Zakharov for many inspiring discussions.

I am deeply grateful to the organizers of the QCD at the Extremes conference for their dedication and efforts in fostering an inclusive and closely connected scientific community.

This work was supported by the Russian Science Foundation (Grant No. 25-72-30005).

\bibliography{teryaev_QCDatExtr-arxiv}
\end{document}